\documentclass[a4paper,11pt]{article}
\usepackage{jinstpub} 
\usepackage{lineno}
\usepackage{orcidlink}
\usepackage[nameinlink,noabbrev]{cleveref}
\usepackage{amsmath,mathtools}
\usepackage{placeins}

\title{Simulation of Single-Pion Production Reactions Using the ANL-Osaka DCC Model in the NEUT Neutrino Event Generator}

\author[1,2]{Seisho Abe\note{Corresponding author.}\,\orcidlink{0000-0002-2110-5130}}
\author[2]{Yoshinari Hayato\,\orcidlink{0000-0002-8683-5038}}
\author[3]{and Toru Sato\,\orcidlink{0000-0001-5216-5657}}
\affiliation[1]{RIKEN Nishina Center, Wako, Saitama, 351-0198, Japan}
\affiliation[2]{Kamioka Observatory, Institute for Cosmic Ray Research, \\University of Tokyo, Kamioka, Gifu, 506-1205, Japan}
\affiliation[3]{Research Center for Nuclear Physics, the University of Osaka, Ibaraki, Osaka, 567-0047, Japan}

\emailAdd{seisho.abe@riken.jp}

\abstract{
Three key improvements have been implemented in the ANL-Osaka Dynamical Coupled-Channel (DCC) model for single-pion production (SPP) within the NEUT neutrino event generator.
First, the invariant-mass upper limit is adjusted to $W=2.0\,\mathrm{GeV}$ to ensure a consistent transition to deep inelastic scattering.
Second, the Adler frame effect is incorporated to enable a full simulation of pion and nucleon kinematics in SPP.
Finally, binding energy effects are introduced to improve the description of interactions on nuclear targets.
These updates significantly enhance the physical accuracy of SPP simulations in NEUT, offering a substantial advancement over the legacy Rein--Sehgal model for precision physics analyses.
}


\arxivnumber{2612.10281} 

\begin{document}
\maketitle
\flushbottom
\section{Introduction}\label{sec:intro}
As neutrino physics enters a precision era, controlling systematic uncertainties becomes a critical challenge for next-generation experiments exploring neutrino oscillations and nucleon decay, such as Hyper-Kamiokande~\cite{Hyper-Kamiokande:2025fci}, DUNE~\cite{DUNE:PhysRevD.105.072006}, and JUNO~\cite{JUNO:Abusleme2026}.
In the sub-GeV to few-GeV energy range relevant to these experiments, single-pion production (SPP) is a major interaction channel, serving as either a signal or a primary background source depending on the analysis.
Undetected pions from SPP can bias neutrino energy reconstruction, which is a critical issue in current-generation oscillation experiments as well, such as Super-Kamiokande~\cite{SK:PhysRevD.109.072014}, T2K~\cite{T2K:PhysRevD.108.072011}, and NOvA~\cite{Nova:x53y-2b86}.
Furthermore, single-$\pi^0$ production constitutes the dominant background in nucleon decay searches such as $p \rightarrow e^+ \pi^0$~\cite{SK:NDK:PhysRevD.102.112011}.
Because detector responses and signal selection efficiencies are estimated using Monte Carlo neutrino event generators, improving the physical accuracy of SPP models within these generators is essential for reducing such systematic uncertainties.

The neutrino event generator NEUT~\cite{NEUT:Hayato2021} is widely used in experiments such as Super-Kamiokande~\cite{SK:PhysRevD.109.072014} and T2K~\cite{T2K:PhysRevD.108.072011}.
Historically, NEUT has employed the legacy Rein--Sehgal model with the Berger--Sehgal lepton-mass correction~\cite{RS:rein_sehgal_1981,BS:PhysRevD.76.113004}.
Although this model accounts for interference among resonances, the nonresonant background is added incoherently, neglecting interference terms between resonant and nonresonant amplitudes.
In contrast, the ANL-Osaka Dynamical Coupled-Channel (DCC) model provides a theoretical framework that incorporates full interference, including nonresonant backgrounds~\cite{DCC:PhysRevD.92.074024}.

While the DCC model was initially implemented in NEUT for both neutrino and electron scattering~\cite{DCC:Yamauchi:2024Ry,Abe:2025:PhysRevD.111.033006}, further refinements are required for consistent event generation across the full kinematic phase space and for nuclear targets.
In this work, we implement three key improvements to the DCC model in NEUT:
first, we adjust the invariant-mass upper limit for a consistent transition to deep inelastic scattering (\Cref{sec:Totcrs});
second, we incorporate the Adler frame effect to achieve a full simulation of pion and nucleon kinematics (\Cref{sec:5D_dcc});
and finally, we introduce the binding energy effect to improve the description of nuclear effects (\Cref{sec:Eb}).
This paper presents the detailed implementation of these features and evaluates their impacts on cross-section predictions and particle kinematics.
All these features are available from NEUT version 6.3.1.

\section{Neutrino Cross Sections of the DCC Model}\label{sec:Totcrs}
The DCC model was developed by analyzing pion- and photon-induced reaction data on nucleons, such as $\pi N,\,\gamma N \rightarrow \pi N,\,\eta N,\,K\Lambda,\,K\Sigma$~\cite{DCC:PhysRevD.92.074024}.
These reaction channels are strongly coupled to each other; therefore, multichannel coupling is taken into account to ensure unitarity.
Another feature of the DCC model is its capability to predict kaon and double-pion production.
Note, however, that the current DCC implementation in NEUT is limited to SPP; other channels, such as kaon and double-pion production, have not yet been implemented.

The DCC model covers the kinematic region of the invariant mass $W\leq2.1\,\mathrm{GeV}$ and the four-momentum transfer squared $Q^2\leq3.0\,\mathrm{GeV}^2$.
The previous implementation~\cite{DCC:Yamauchi:2024Ry,Abe:2025:PhysRevD.111.033006} directly inherited this kinematic coverage.
In NEUT, however, the boundary between SPP and deep inelastic scattering (DIS) is at $W=2.0$\,GeV~\cite{NEUT:Hayato2021}.
To align the model with this SPP--DIS boundary in NEUT, the upper limit of $W$ for the DCC model is modified to $2.0\,\mathrm{GeV}$. 

\begin{figure}[htbp]
    \centering
    \includegraphics[width=0.32\linewidth]{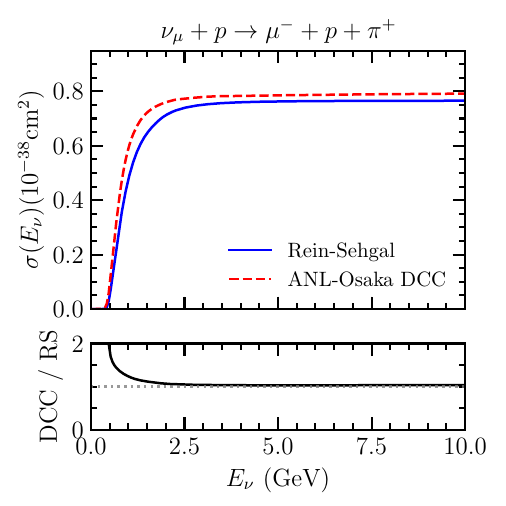}
    \hfill
    \includegraphics[width=0.32\linewidth]{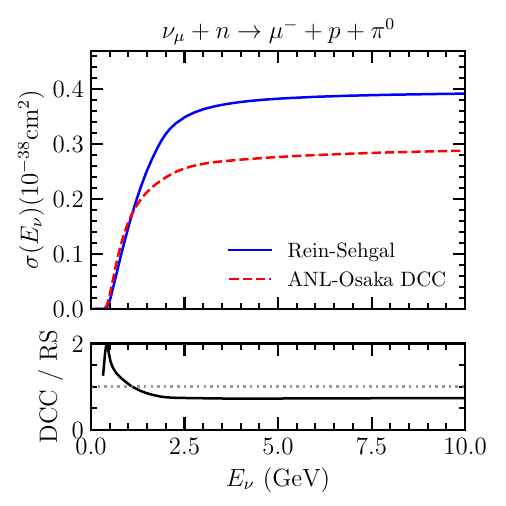}
    \hfill
    \includegraphics[width=0.32\linewidth]{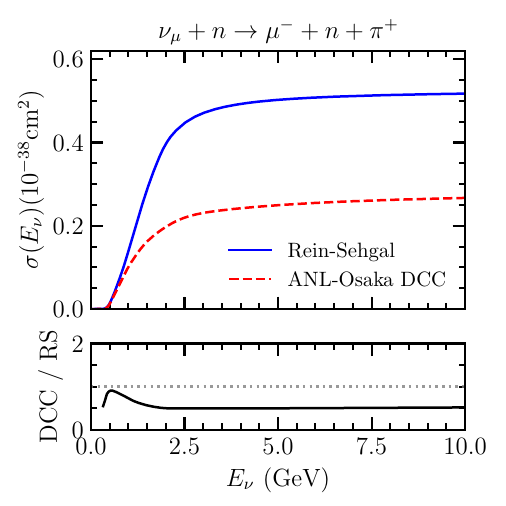}
    \caption{Comparisons of $\nu_\mu$ charged-current cross sections on a free nucleon.
    The blue line represents the Rein--Sehgal model with the Berger--Sehgal lepton mass effect correction (RS)~\cite{RS:rein_sehgal_1981,BS:PhysRevD.76.113004} and the red line represents the ANL-Osaka DCC model~\cite{DCC:PhysRevD.92.074024}. The lower panels show the ratio of the DCC cross section to the RS model ($\sigma_{\mathrm{DCC}}/\sigma_{\mathrm{RS}}$). Both cross sections are integrated over $W<2.0\,\mathrm{GeV}$.}
    \label{fig:DCC_RS_Xsec_CC_nu}
\end{figure}

\begin{figure}[htbp]
    \centering
    \includegraphics[width=0.32\linewidth]{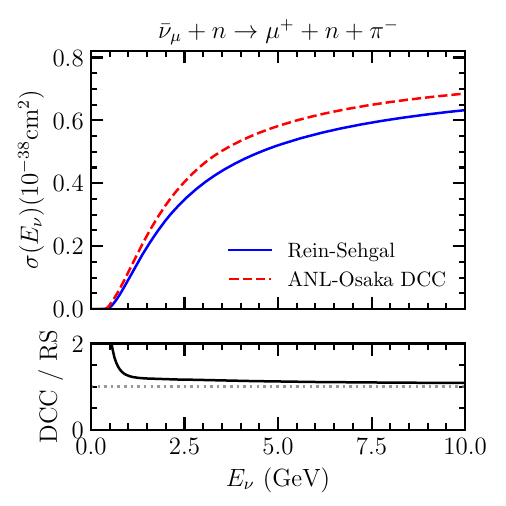}
    \hfill
    \includegraphics[width=0.32\linewidth]{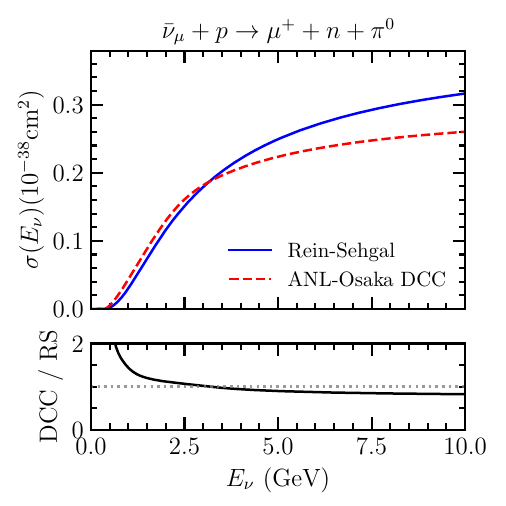}
    \hfill
    \includegraphics[width=0.32\linewidth]{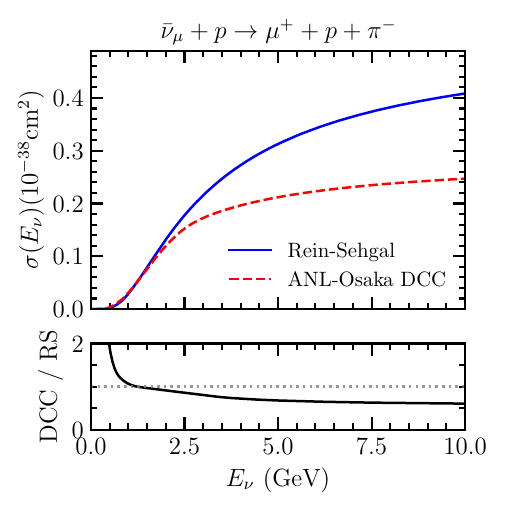}
    \caption{The same as \Cref{fig:DCC_RS_Xsec_CC_nu}, but for $\bar\nu_\mu$ charged-current cross sections.}
    \label{fig:DCC_RS_Xsec_CC_nubar}
\end{figure}

\begin{figure}[htbp]
    \centering
    \includegraphics[width=0.24\linewidth]{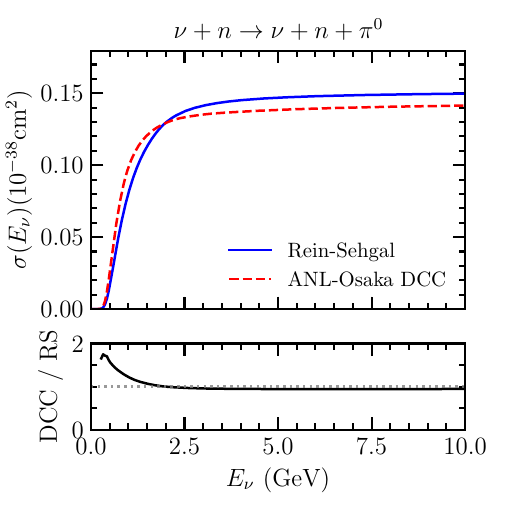}
    \hfill
    \includegraphics[width=0.24\linewidth]{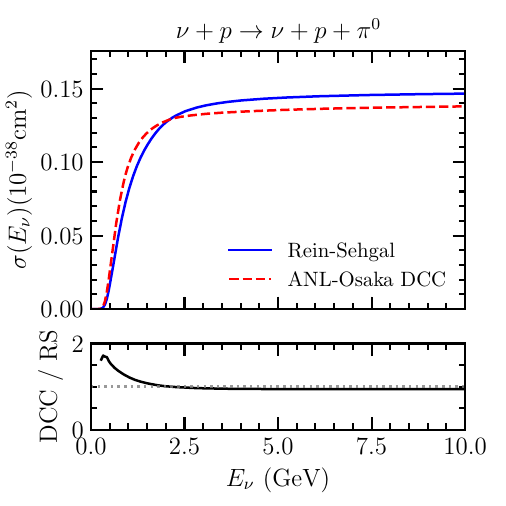}
    \hfill
    \includegraphics[width=0.24\linewidth]{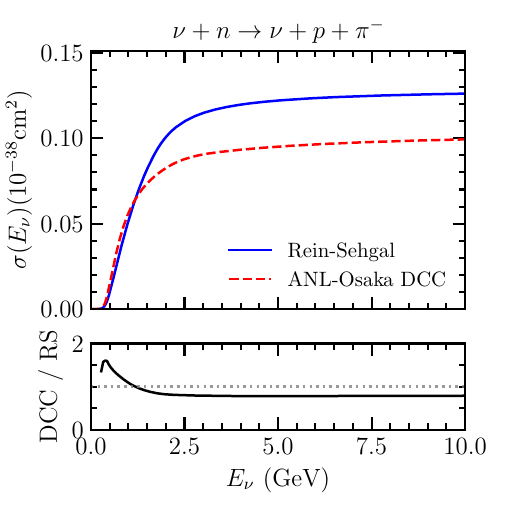}
    \hfill
    \includegraphics[width=0.24\linewidth]{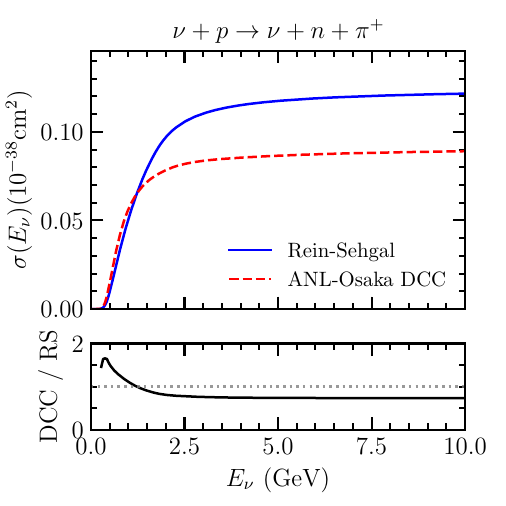}
    \caption{The same as \Cref{fig:DCC_RS_Xsec_CC_nu}, but for neutral-current neutrino interactions.}
    \label{fig:DCC_RS_Xsec_NC_nu}
\end{figure}

\begin{figure}[htbp]
    \centering
    \includegraphics[width=0.24\linewidth]{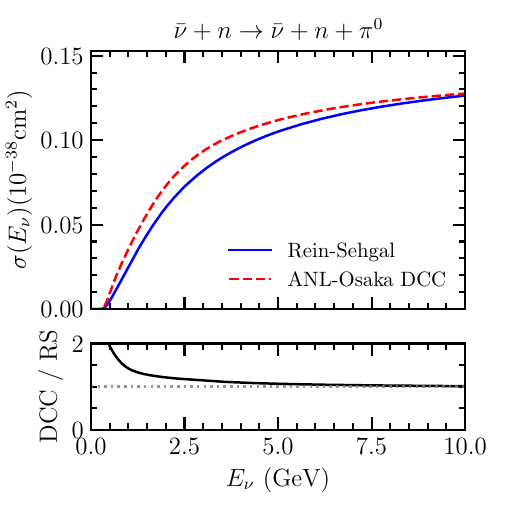}
    \hfill
    \includegraphics[width=0.24\linewidth]{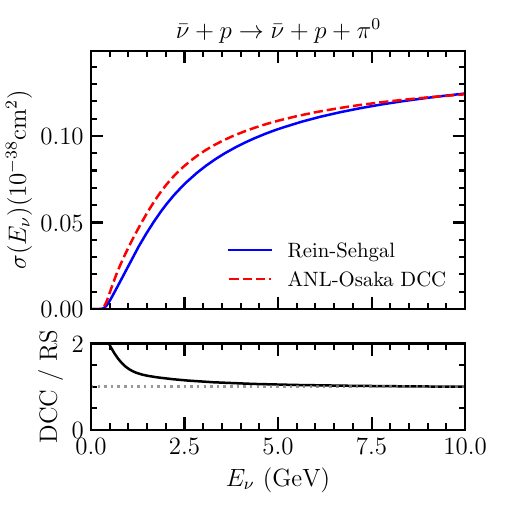}
    \hfill
    \includegraphics[width=0.24\linewidth]{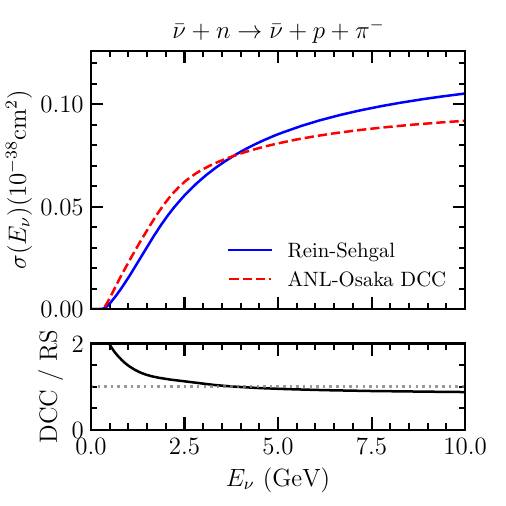}
    \hfill
    \includegraphics[width=0.24\linewidth]{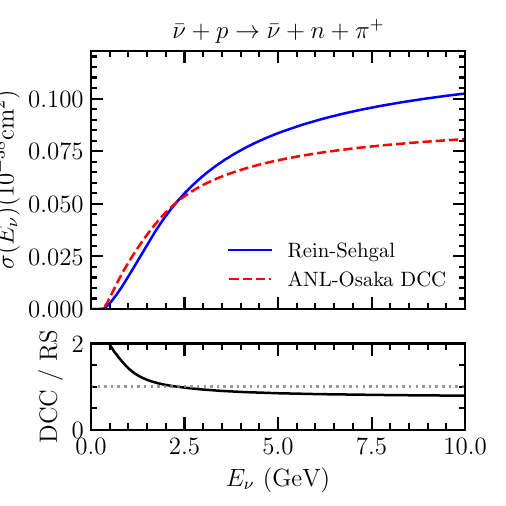}
    \caption{The same as \Cref{fig:DCC_RS_Xsec_CC_nu}, but for neutral-current antineutrino interactions.}
    \label{fig:DCC_RS_Xsec_NC_nubar}
\end{figure}

\Cref{fig:DCC_RS_Xsec_CC_nu,fig:DCC_RS_Xsec_CC_nubar,fig:DCC_RS_Xsec_NC_nu,fig:DCC_RS_Xsec_NC_nubar} show comparisons of the total cross sections between the Rein--Sehgal and DCC models as a function of neutrino energy for free nucleons.
The discrepancy between the two models varies significantly depending on the interaction channel.
For the major charged-current (CC) channels ($\nu_l p \rightarrow l^- p \pi^+$ and $\bar\nu_l n \rightarrow l^+ n\pi^-$), dominated by the $\Delta(1232)$ resonance, the DCC model yields a systematically larger cross section than the Rein--Sehgal model over the entire energy range.
For other CC and neutral-current (NC) channels, however, the relative differences vary depending on the neutrino energy and interaction channel.
These discrepancies arise from various factors, including differences in axial-vector form factors, nonresonant background amplitudes, and interference between resonant and nonresonant amplitudes.


\section{Incorporating the Adler Frame Effect} \label{sec:5D_dcc}
\begin{figure}[htbp]
    \centering
    \includegraphics[width=0.6\linewidth]{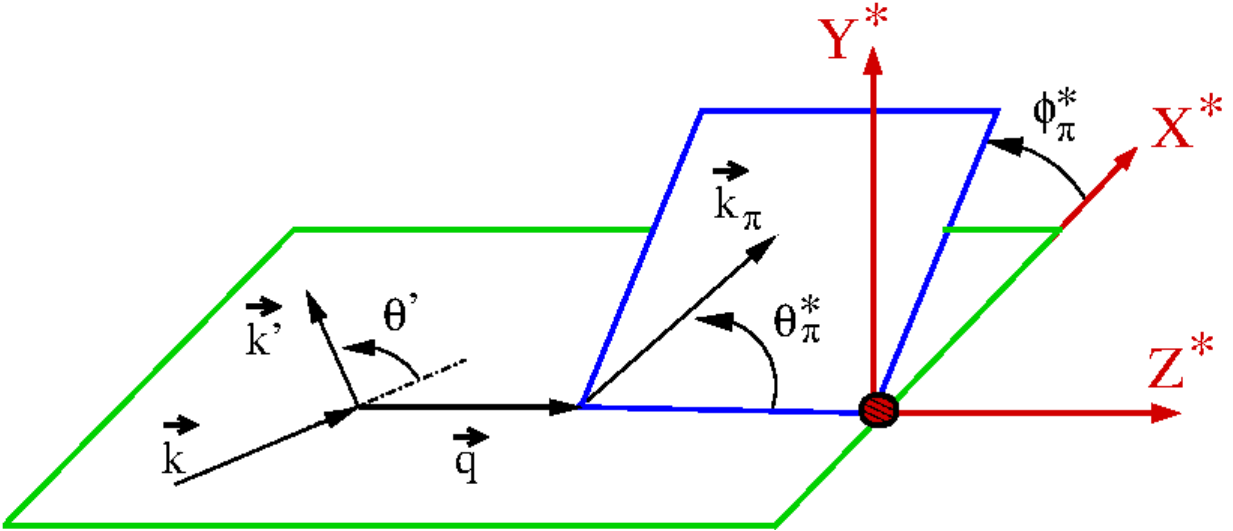}
    \caption{The definition of the Adler frame with respect to the scattering planes and angles. The $X^*Y^*Z^*$ axes are defined in the resonance rest frame, with $Z^*$ aligned with the direction of the three-momentum transfer $\vec{q}$. The figure is taken from Ref.~\cite{DCC:PhysRevD.98.073001}.}
    \label{fig:AdlerFrame}
\end{figure}

In the previous implementation of the DCC model, an isotropic pion angular distribution in the resonance rest frame was assumed for simplicity.
\Cref{fig:AdlerFrame} shows the definition of the resonance rest frame, often referred to as the Adler frame, where the pion angles are defined by $\cos\theta_\pi^*$ and $\phi_\pi^*$.
Because realistic pion angular distributions are known to be highly anisotropic~\cite{DCC:PhysRevD.98.073001,HNV:PhysRevD.76.033005,Ghent:PhysRevD.103.053003}, this simplification is expected to bias the pion and nucleon kinematics.
To achieve a full simulation of both lepton and hadron kinematics, an updated DCC model incorporating the Adler frame effect has been implemented.
The four-dimensional differential cross section is given by
\begin{equation}
    \frac{d^4\sigma}{dW\,dQ^2\,d\cos\theta^*_\pi\,d\phi^*_\pi}(E_\nu) = 
    \begin{dcases*}
        \frac{1}{4\pi}\frac{d^2\sigma}{dW\,dQ^2}(E_\nu) & \text{Previous: Isotropic,}\\
        \left(\frac{d^4\sigma}{dW\,dQ^2\,d\cos\theta^*_\pi \,d\phi^*_\pi}\right)_{\text{full}}(E_\nu) & \text{New: Full calculation.}
    \end{dcases*}
\end{equation}
The full four-dimensional differential cross section can be expressed as
\begin{equation}
\left(\frac{d^4\sigma}{dW\,dQ^2\,d\cos\theta^*_\pi \,d\phi^*_\pi}\right)_{\text{full}}=
A + B\cos\phi^*_\pi + C\cos2\phi^*_\pi + D\sin\phi^*_\pi + E\sin2\phi^*_\pi.
\end{equation}
Here, $A$, $B$, $C$, $D$, and $E$ are structure functions that depend on $E_\nu$,\,$W$, $Q^2$, and $\cos\theta_\pi^*$.
For example, for CC interactions, the structure function $A$ can be expressed in terms of $A^*$ in Ref.~\cite{DCC:PhysRevD.98.073001} as $A=G_F^2W/(4\pi M E_\nu^2)A^*$, where $M$ represents the nucleon mass.
Note that upon integration over the full azimuthal angle $\phi_\pi^*$, all $\phi_\pi^*$-dependent terms vanish, leaving only the $\phi_\pi^*$-independent term $A$, i.e., $d^2\sigma/(dW\,dQ^2)=2\pi\int d\cos\theta^*_\pi A$.
Under a parity transformation, the azimuthal angle transforms as $\phi_\pi^* \to 2\pi - \phi_\pi^*$, leaving the $\cos\phi_\pi^*$ and $\cos 2\phi_\pi^*$ terms invariant while reversing the signs of the $\sin\phi_\pi^*$ and $\sin 2\phi_\pi^*$ terms.
Consequently, the terms associated with $A$, $B$, and $C$ are parity-conserving, whereas those associated with $D$ and $E$ are parity-violating.
These parity-violating terms produce an asymmetry in the pion angular distribution above and below the lepton scattering plane.

In the previous implementation, the differential cross section $d^2\sigma/(dW\,dQ^2)$ was calculated using tabulated structure functions, whereas the new calculation employs tabulated multipole amplitudes.
Because the multipole amplitudes have higher dimensionality than the structure functions, this method inherently increases computation time and memory consumption.
By optimizing the event-generation code, we achieved an event sampling speed of $\sim 5\times10^{-3}$\,s/event.
This execution time represents about a factor-of-three increase compared to the previous calculation, while the memory usage increases from $\sim 0.5$\,GB to $\sim 3$\,GB.
These computational costs remain acceptable for general-purpose applications, including high-statistics event production for large-scale neutrino detectors.

The Rein--Sehgal model implementation in NEUT offers several configurations for the pion angular distribution.
These include the full prescription by Rein~\cite{Rein1987}, as well as a simplified one where anisotropic distributions are calculated only for the $\Delta(1232)$ resonance, while isotropic distributions are assumed for higher resonances and nonresonant background.
In this study, the latter configuration---with anisotropy restricted to the $\Delta(1232)$ resonance---is adopted, as it is the default setup in NEUT and widely used in Super-Kamiokande and T2K analyses.

\begin{figure}[htbp]
    \centering
    \includegraphics[width=0.32\linewidth]{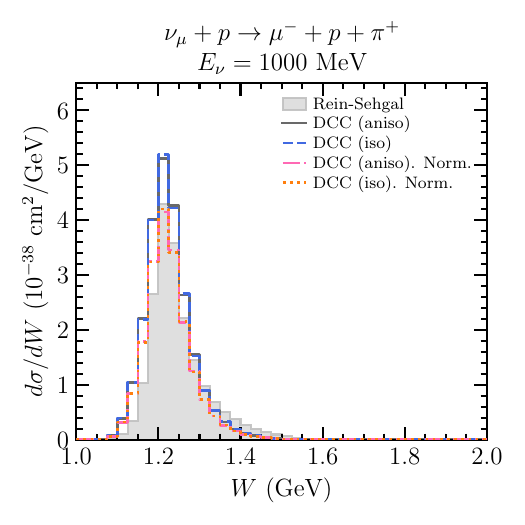}
    \hfill
    \includegraphics[width=0.32\linewidth]{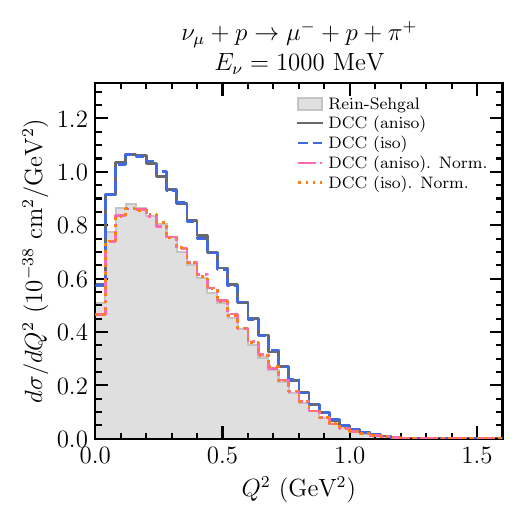}
    \hfill
    \includegraphics[width=0.32\linewidth]{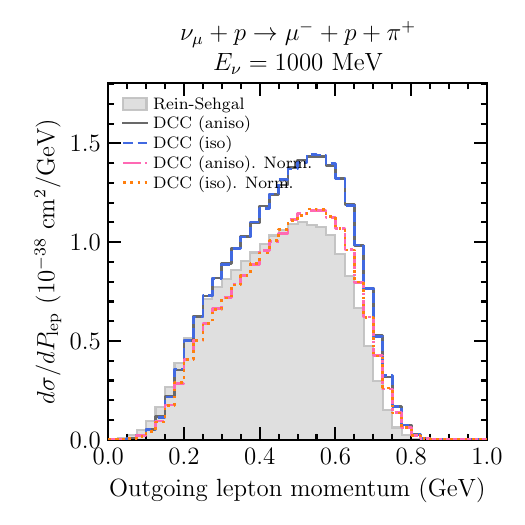}
    \\
    \includegraphics[width=0.32\linewidth]{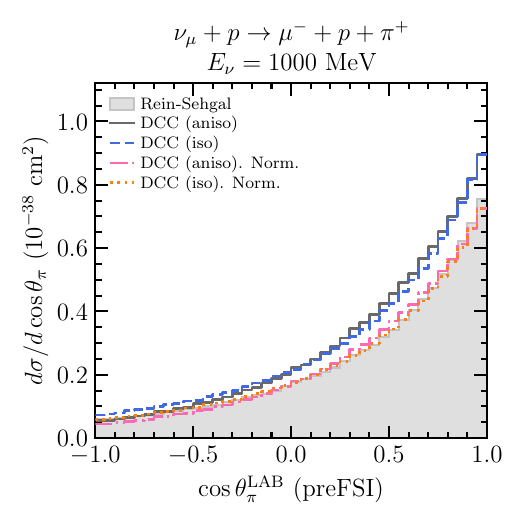}
    \hfill
    \includegraphics[width=0.32\linewidth]{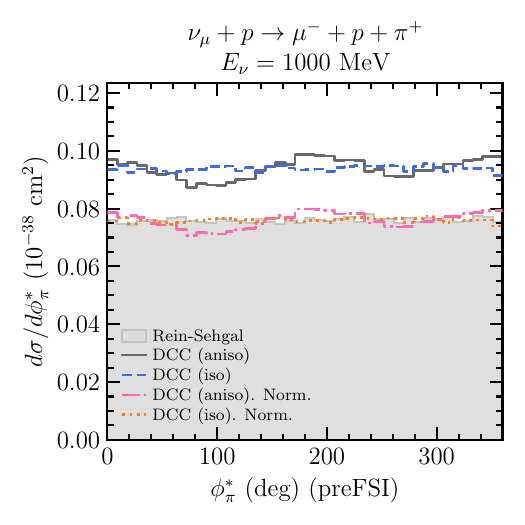}
    \hfill
    \includegraphics[width=0.32\linewidth]{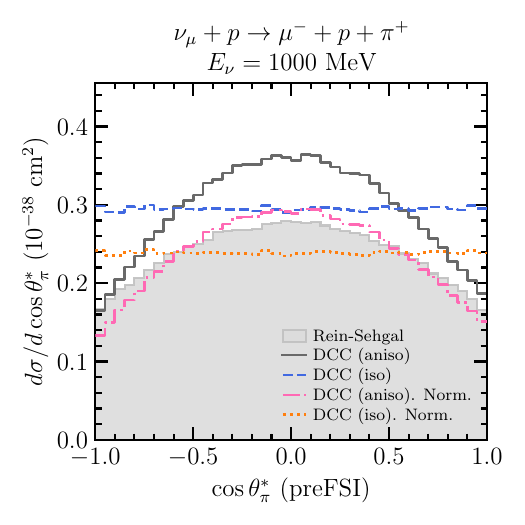}
    \\
    \includegraphics[width=0.32\linewidth]{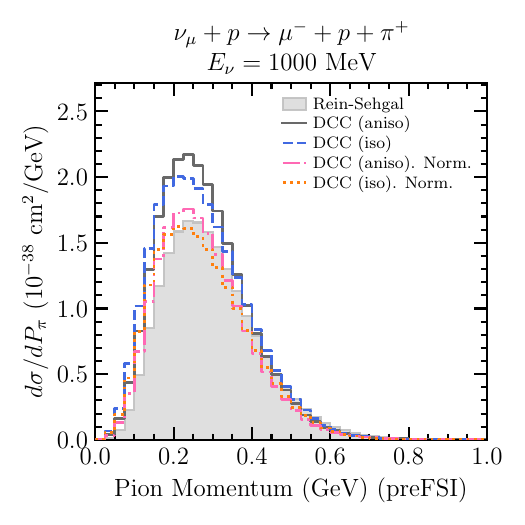}
    \hfill
    \includegraphics[width=0.32\linewidth,trim={0 10 500 10},clip]{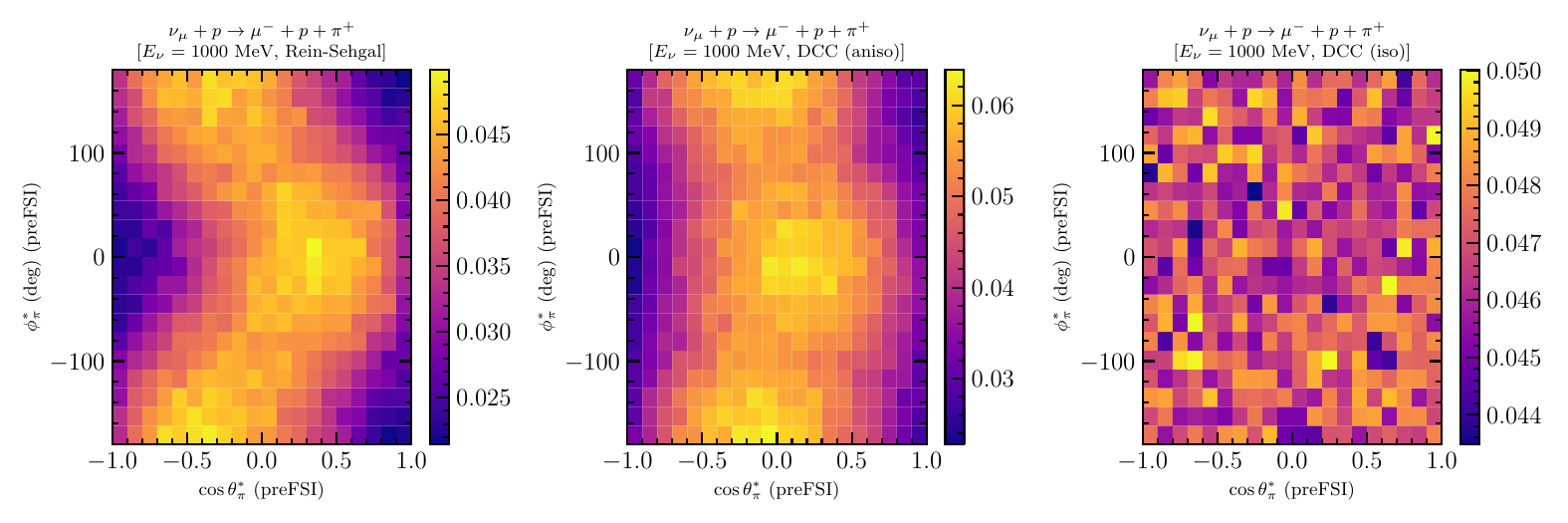}
    \hfill
    \includegraphics[width=0.32\linewidth,trim={250 10 250 10},clip]{fig/fig_RS_C_numu_CC_1_1000_pi_adler_phi_costheta.pdf}
    \caption{Comparisons of differential cross sections per nucleon as a function of $W$, $Q^2$ and pre-FSI (final-state interaction) pion kinematics for $\nu_\mu p \rightarrow \mu^- p \pi^+$, with a monochromatic neutrino energy of 1000\,MeV on a carbon target.
    $\cos\theta_\pi^{\mathrm{LAB}}$ represents the laboratory-frame pion scattering angle with respect to the incoming neutrino direction.
    The gray shaded histogram represents the Rein--Sehgal model.
    The black and blue lines represent the previous (isotropic) and new (anisotropic) DCC models.
    The orange and magenta lines also denote the previous and new DCC models, respectively, but normalized to the Rein--Sehgal model for shape comparison.
    The black and blue lines for $W$, $Q^2$, and outgoing lepton momentum are identical within statistical fluctuations because the Adler frame effect does not affect these variables.
    }
    \label{fig:DCC_RS_numu}
\end{figure}

\begin{figure}[htbp]
    \centering
    \includegraphics[width=0.32\linewidth]{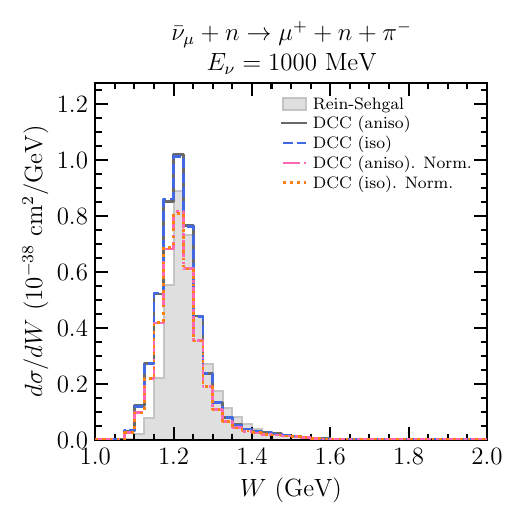}
    \hfill
    \includegraphics[width=0.32\linewidth]{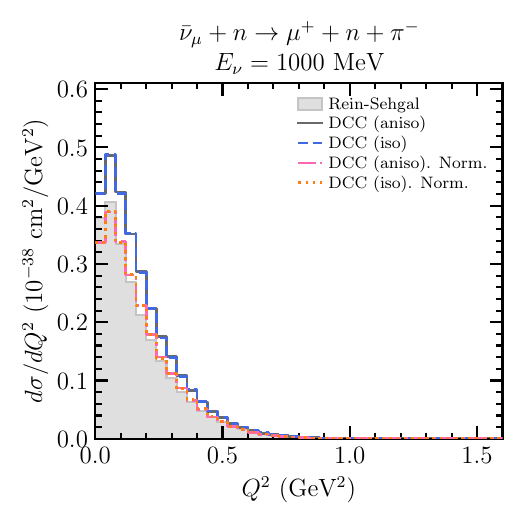}
    \hfill
    \includegraphics[width=0.32\linewidth]{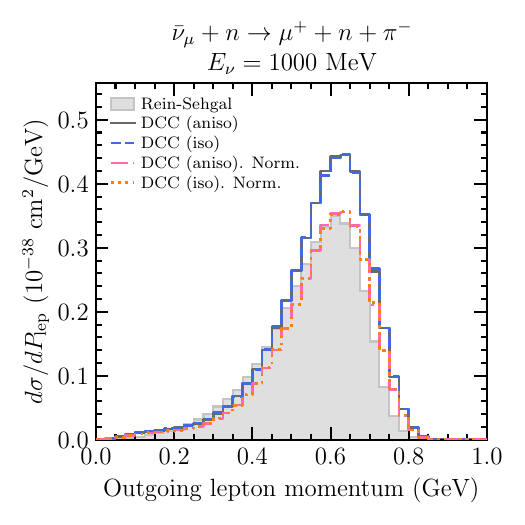}
    \\
    \includegraphics[width=0.32\linewidth]{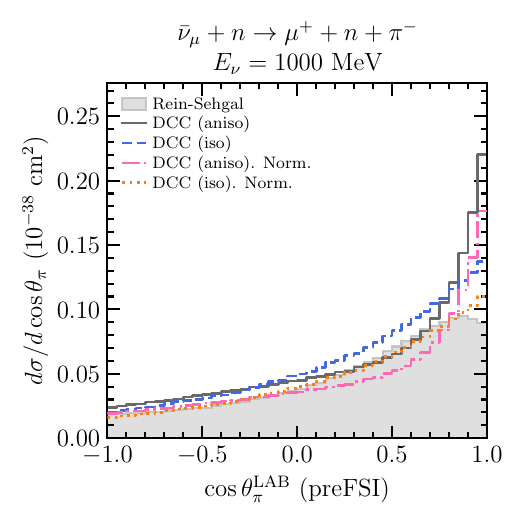}
    \hfill
    \includegraphics[width=0.32\linewidth]{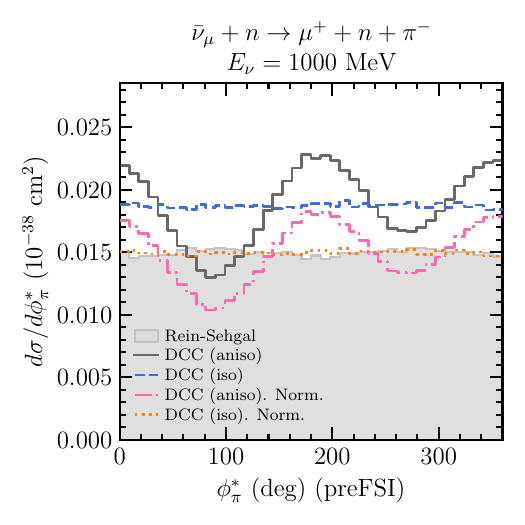}
    \hfill
    \includegraphics[width=0.32\linewidth]{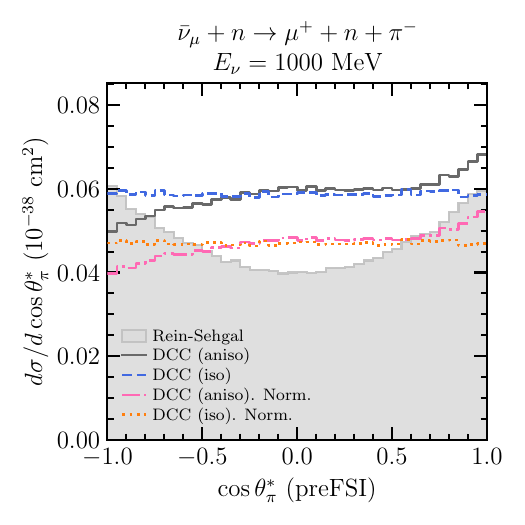}
    \\
    \includegraphics[width=0.32\linewidth]{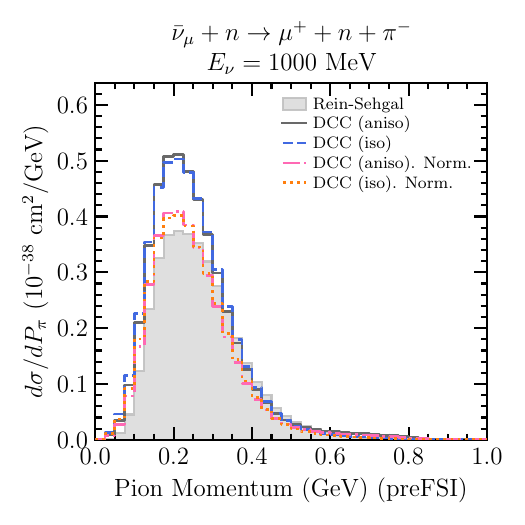}
    \hfill
    \includegraphics[width=0.32\linewidth,trim={0 10 500 10},clip]{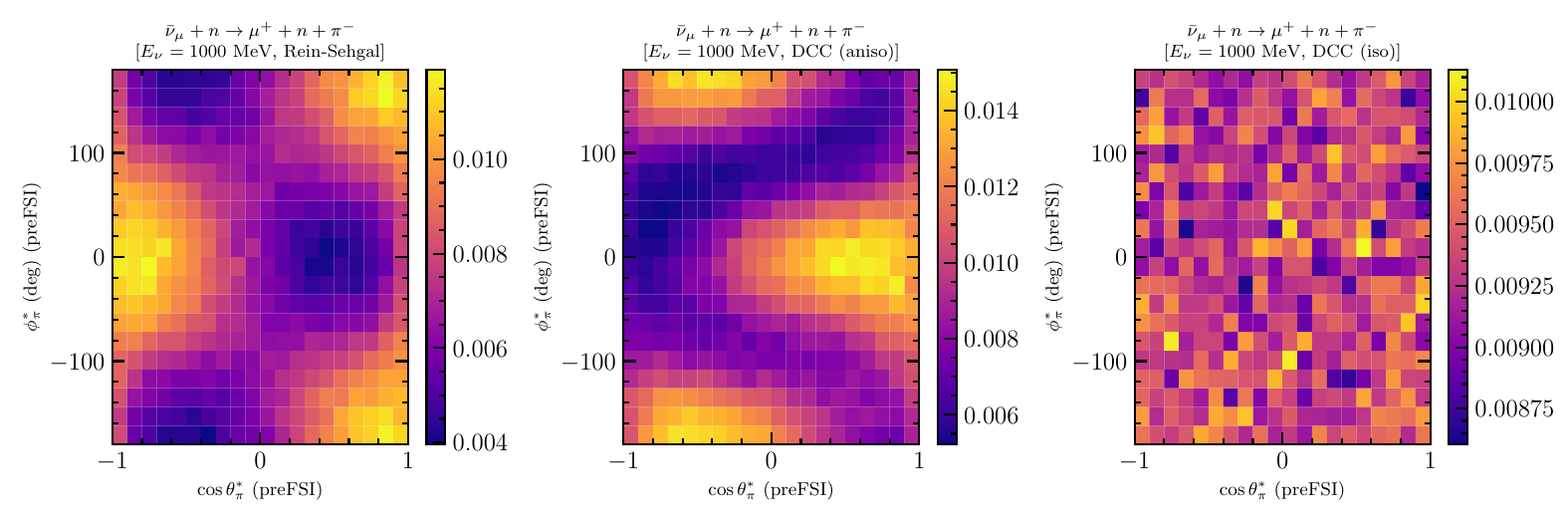}
    \hfill
    \includegraphics[width=0.32\linewidth,trim={250 10 260 10},clip]{fig/fig_RS_C_numubar_CC_1_1000_pi_adler_phi_costheta.pdf}
    \caption{The same as \Cref{fig:DCC_RS_numu}, but for $\bar\nu_\mu n\rightarrow \mu^+ n \pi^-$.}
    \label{fig:DCC_RS_numubar}
\end{figure}

\begin{figure}[htbp]
    \centering
    \includegraphics[width=0.32\linewidth]{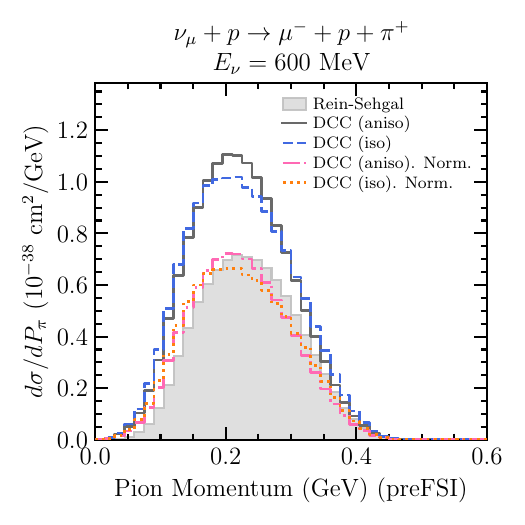}
    \hfill
    \includegraphics[width=0.32\linewidth]{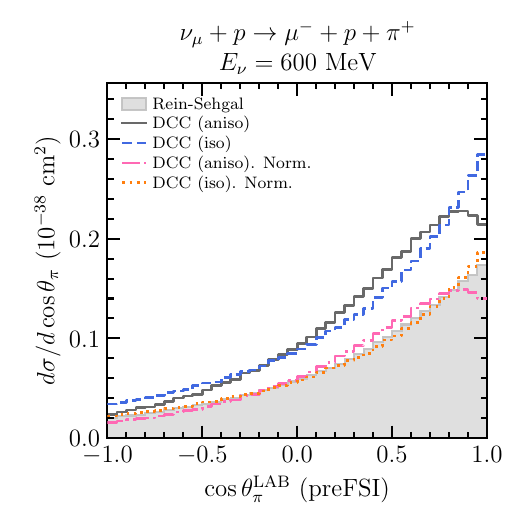}
    \hfill
    \includegraphics[width=0.32\linewidth]{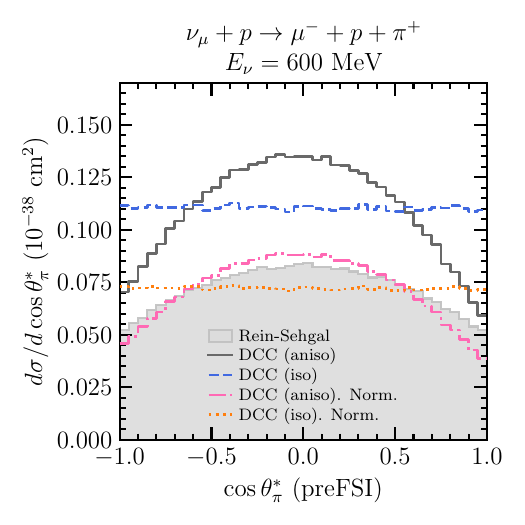}
    \caption{The same as \Cref{fig:DCC_RS_numu}, but for $E_\nu=600$\,MeV.}
    \label{fig:DCC_RS_numu_600}
\end{figure}

\begin{figure}[htbp]
    \centering
    \includegraphics[width=0.32\linewidth]{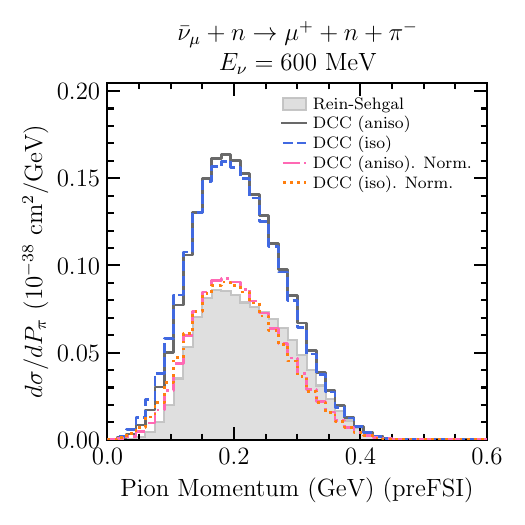}
    \hfill
    \includegraphics[width=0.32\linewidth]{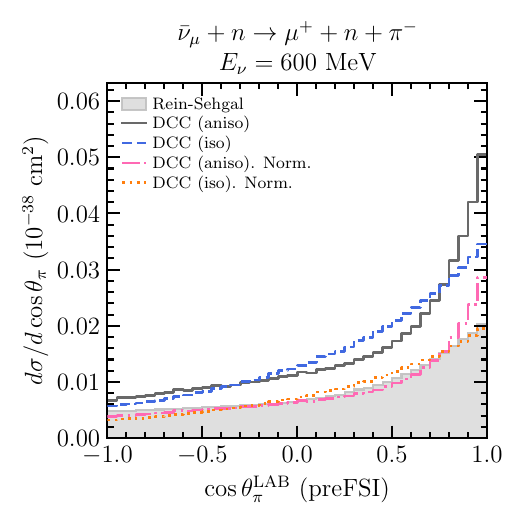}
    \hfill
    \includegraphics[width=0.32\linewidth]{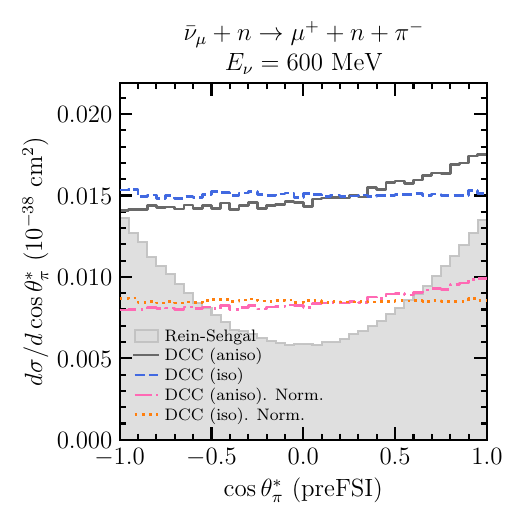}
    \caption{The same as \Cref{fig:DCC_RS_numu}, but for $\bar\nu_\mu n\rightarrow \mu^+ n \pi^-$ with $E_\nu=600$\,MeV.}
    \label{fig:DCC_RS_numubar_600}
\end{figure}

\Cref{fig:DCC_RS_numu,fig:DCC_RS_numubar} show comparisons of differential cross sections between the Rein--Sehgal and DCC models at $E_\nu=1000$\,MeV.
Introducing the anisotropic distribution affects both the angular and momentum distributions of the outgoing pion.
The effect is most prominent in the forward region of the pion angular distribution in the laboratory frame $\cos\theta_\pi^{\mathrm{LAB}}$.
For antineutrinos, a higher event yield at $\cos\theta_\pi^*\simeq1$ (parallel to the three-momentum transfer) enhances the cross section for forward-going pions near $\cos\theta_\pi^\mathrm{LAB}\simeq1$.
In contrast, for neutrinos, no significant change is observed in the distributions.
However, since the Adler angle distributions exhibit a strong dependence on neutrino energy, this trend differs at $E_\nu=600$\,MeV (\Cref{fig:DCC_RS_numu_600,fig:DCC_RS_numubar_600}).
At this energy, a large difference in $\cos\theta_\pi^{\mathrm{LAB}}$ also appears for neutrinos, where a lower event yield at $\cos\theta_\pi^*\simeq1$ suppresses the cross section of forward-going pions near $\cos\theta_\pi^\mathrm{LAB}\simeq1$.

The Adler angular distributions of the Rein--Sehgal and DCC models are found to be similar for neutrinos.
Similarly, the HNV~\cite{HNV:PhysRevD.76.033005} and Ghent~\cite{Ghent:PhysRevD.103.053003} models yield comparable distributions.
All models agree well in shape with the ANL~\cite{ANL:PhysRevD.25.1161} and BNL~\cite{BNL:PhysRevD.34.2554} data~\cite{DCC:PhysRevD.98.073001}.
However, a significant difference exists for antineutrinos. 
The HNV and Ghent models exhibit a nearly parabolic distribution that is closer to the Rein--Sehgal model than to the DCC model~\cite{HNV:PhysRevD.76.033005,DCC:PhysRevD.98.073001,Ghent:PhysRevD.103.053003}, despite differences in their curvature.
In contrast, the DCC model predicts a relatively flat distribution compared to the other models.
Due to the lack of experimental data for this antineutrino channel, these model predictions cannot currently be validated or constrained.


\section{Implementation of Binding Energy} \label{sec:Eb}
\subsection{Implementation}
\begin{figure}[htbp]
    \centering
    \includegraphics[width=0.40\linewidth]{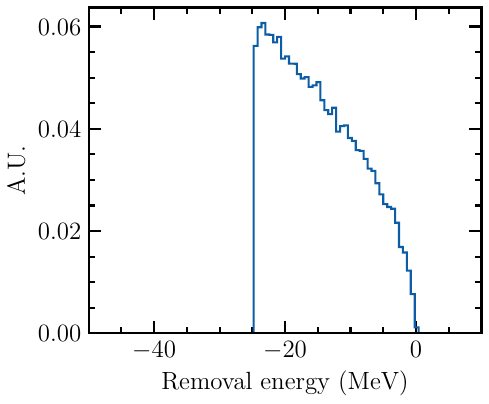}
    \caption{Removal energy distribution before introducing the binding energy. The relativistic Fermi gas (RFG) model is employed for the target nucleon momentum distribution.
    The Fermi momentum is set to 217\,MeV.
    }
    \label{fig:Erem_before}
\end{figure}

In the previous SPP implementation of NEUT, the four-momentum of the target nucleon $p_N=(E,\mathbf{p})$ was defined using the on-shell mass $M$, i.e., $E=\sqrt{\mathbf{p}^2+M^2}$.
SPP interactions were simulated in the nucleon rest frame and boosted to the laboratory frame, without applying any energy subtraction corresponding to the binding energy.
This resulted in an unphysical negative removal energy, as shown in \Cref{fig:Erem_before}.
The removal energy for SPP can be defined as 
\begin{equation}
E_{\text{rem}}=E_\nu+M-E_{l}-E_N- E_{\pi},
\end{equation}
where $E_\nu$, $E_l$, $E_N$, and $E_\pi$ denote the energies of the incoming neutrino, outgoing lepton, outgoing nucleon, and outgoing pion, respectively.
Here, the recoil energy of the residual nucleus is neglected.
A negative removal energy indicates that the total energy of outgoing particles exceeds the incoming neutrino energy by the kinetic energy of the target nucleon motion.
Consequently, the removal energy reaches down to approximately $-25$\,MeV, corresponding to the negative Fermi energy for a Fermi momentum of 217\,MeV.
This simplified nuclear modeling can critically affect calorimetric energy reconstruction, such as that performed in NOvA~\cite{Nova:x53y-2b86}.

To avoid this unphysical behavior, the binding energy effect is incorporated into the DCC model in NEUT.
The target nucleon four-momentum $p_N$ is modified by the binding energy $E_\text{b}$ following the NuWro implementation: $p'_N=(E',\mathbf{p})$ where $E'=E-E_\text{b}$~\cite{NuWro:JUSZCZAK2006211}.
The binding energy $E_\text{b}$ is defined for each nuclear model as follows:
\begin{equation}\label{eq:E_B}
    E_\text{b}=
    \begin{cases*}
        34\text{\,MeV} & \text{for RFG (relativistic Fermi gas),}\\
        E_\text{F} + 7\text{\,MeV} & \text{for LFG (local Fermi gas),}\\
        E-M+\tilde{E} & \text{for SF (Spectral Function)},
    \end{cases*}
\end{equation}
where $E_\text{F}=\sqrt{\mathbf{p}_\text{F}^2+M^2}-M$ is the Fermi energy with the Fermi momentum $\mathbf{p}_\text{F}$ based on the three-parameter Fermi model~\cite{LFG:DEJAGER1974479}, and $\tilde{E}$ is the removal energy provided by the SF~\cite{SF:BENHAR1994493,SF:PhysRevD.72.053005,SF:PhysRevC.110.054612}.
It should be noted that the $34\text{\,MeV}$ value used in the RFG model lacks a strong physical basis, whereas the $7\text{\,MeV}$ offset in the LFG model reflects the average binding energy per nucleon.
Neither parameter strictly corresponds to the single-nucleon knockout threshold.
Since the SF is available only for protons, an additional correction is applied for neutrons by shifting the removal energy by $\Delta\tilde{E}$, analogous to the treatment in quasielastic (QE) interactions~\cite{KDAR:bt2f-15dr}.
The removal energy is corrected as  $\tilde{E}\rightarrow\tilde{E}+\Delta\tilde{E}$ where $\Delta\tilde{E}=2.76\,\mathrm{MeV},\,3.54\,\mathrm{MeV},\text{ and }1.01\,\mathrm{MeV}$ for carbon, oxygen, and iron, respectively~\cite{isotope:firestone_shirley_baglin_chu_zipkin_1997}.
The effective mass $M_{\text{eff}}$ is defined as 
\begin{equation}
    M_{\text{eff}} \equiv \sqrt{E'^2-\mathbf{p}^2}=\sqrt{(E-E_\text{b})^2-\mathbf{p}^2}\approx M-E_\text{b}.
\end{equation}
The effective mass is used to calculate $W$ and $Q^2$.
Consequently, accounting for the binding energy requires a larger energy transfer for given reaction kinematics, leading to a suppression of the cross section.
In this work, the original SF~\cite{SF:BENHAR1994493,SF:PhysRevD.72.053005} is implemented for carbon, oxygen, and iron, along with a new carbon SF with high removal-energy resolution (denoted as SF*)~\cite{SF:PhysRevC.110.054612}.

\begin{figure}[htbp]
    \centering
    \includegraphics[width=0.31\linewidth]{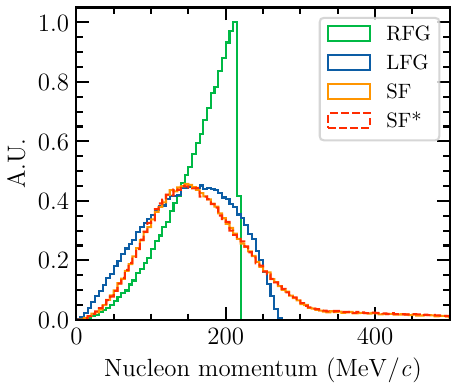}
    \hfill
    \includegraphics[width=0.32\linewidth]{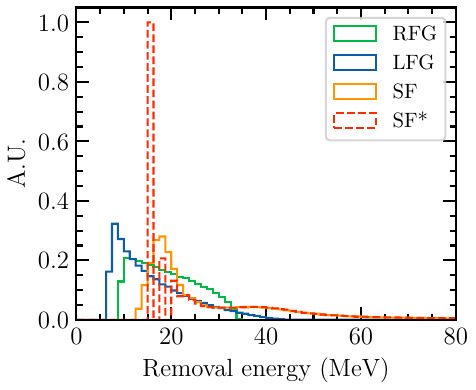}
    \hfill
    \includegraphics[width=0.32\linewidth]{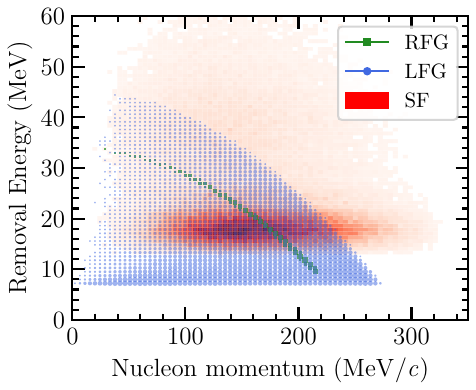}
    \\ \vspace{10pt} 
    \includegraphics[width=0.31\linewidth]{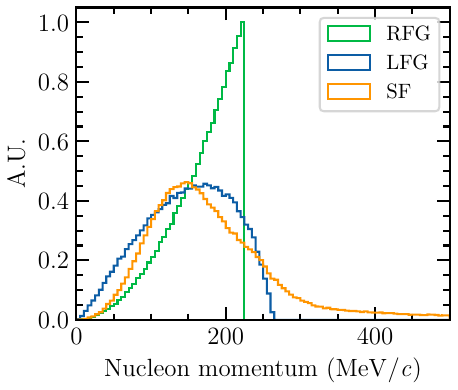}
    \hfill
    \includegraphics[width=0.32\linewidth]{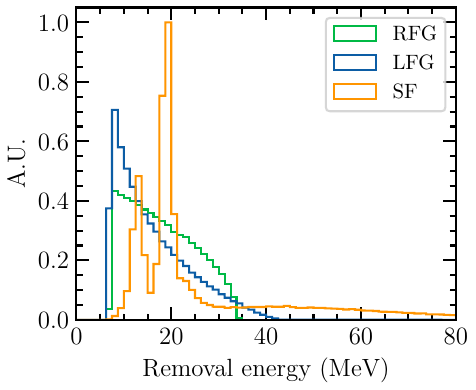}
    \hfill
    \includegraphics[width=0.32\linewidth]{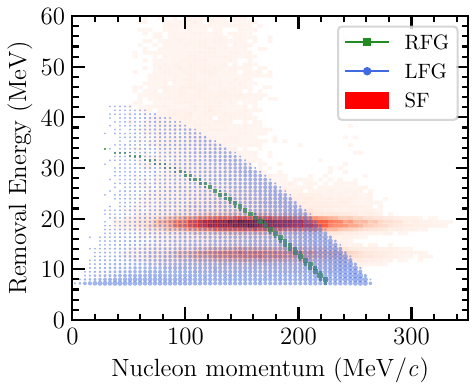}
    \caption{Target proton momentum and removal energy distributions for different nuclear models in single-pion production channels on carbon (top) and oxygen (bottom) after incorporating the binding energy.
    SF* represents the new carbon SF with high removal-energy resolution~\cite{SF:PhysRevC.110.054612}, while SF refers to the original SF~\cite{SF:BENHAR1994493,SF:PhysRevD.72.053005}, which has broader smearing of $p$-hole states.
    Note that SF* is omitted from the two-dimensional distributions of carbon (top-right panel) for clarity.
    }
    \label{fig:Erem_mom}
\end{figure}

\Cref{fig:Erem_mom} shows the target proton momentum and removal energy distributions obtained from the NEUT DCC simulation after introducing the binding energy.
For the RFG model, the removal energy distribution is simply shifted by 34\,MeV relative to the distribution without binding energy (\Cref{fig:Erem_before}), corresponding to the constant value of the binding energy. It results in a minimum removal energy of 9\,MeV.
For the LFG model, the minimum removal energy is 7\,MeV, which corresponds to the constant term in the binding energy (\Cref{eq:E_B}).
For the SF and SF* models, a clear shell structure of $s_{1/2}$ and $p_{3/2}$ (and $p_{1/2}$) states is observed as expected.
SF* distinguishes the low-lying discrete states, namely the ground state and the first and second excited states.
In the high removal-energy region (above $\sim 25$\,MeV) and in the momentum distribution, it is consistent with the original SF.
For neutrons, the removal energy distributions in the SF and SF* models are shifted by $\Delta\tilde{E}$.
These distributions are broadly consistent with those implemented for QE interactions in NEUT~\cite{NEUT:Hayato2021,KDAR:bt2f-15dr}, except for overall shifts in the removal energy for Fermi gas (FG) models arising from the treatment of the minimum removal energy.

Pauli blocking is applied in the same manner as in previous implementations.
The outgoing nucleon is required to have a larger momentum than the Fermi momentum defined by each nuclear model.
Either RFG-based or LFG-based Pauli blocking can be selected for the SF.

\subsection{Impact on Total and Differential Cross Sections}
\begin{figure}[htbp]
    \centering
    \includegraphics[width=0.49\linewidth]{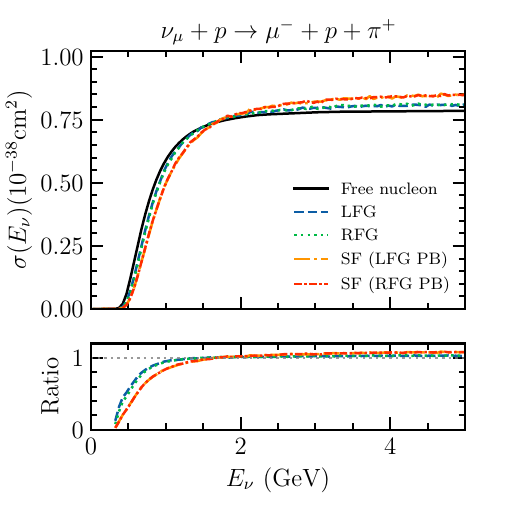}
    \hfill
    \includegraphics[width=0.49\linewidth]{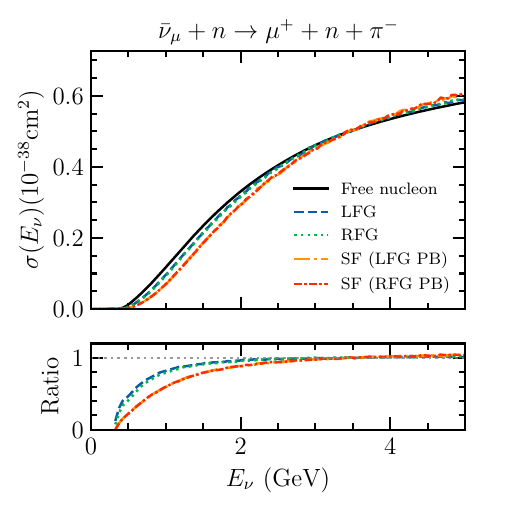}
    \caption{Single-pion production cross sections per nucleon on $^{12}\mathrm{C}$ as a function of $E_\nu$ given by the DCC model in NEUT; $\nu_\mu p \rightarrow \mu^- p \pi^+$ (left) and $\bar\nu_\mu n \rightarrow \mu^+ n \pi^-$ (right).
             The upper panels compare the free-nucleon cross section with various nuclear models (LFG, RFG, and SF with LFG- and RFG-based Pauli blocking (PB)).
             The lower panels show the ratios of each nuclear model cross section to the free-nucleon cross section ($\sigma / \sigma_{\mathrm{Free}}$).}
    \label{fig:xsec_nucmod}
\end{figure}

Introducing the binding energy significantly suppresses the cross section in the low neutrino energy region ($E_\nu \lesssim1$\,GeV) as shown in \Cref{fig:xsec_nucmod}.
At $E_\nu=600$\,MeV, for RFG and LFG models, the cross section is reduced to $\sim70\%$ of the free-nucleon value, whereas the SF model exhibits a stronger suppression, reducing the cross section to $\sim50\%$.
In the high neutrino energy region, the cross section increases slightly.
This enhancement is driven by the initial motion of the target nucleon.
Because the SF model contains a broader high-momentum tail than the RFG and LFG models, it shows a slightly larger increase.
The difference in Pauli blocking options within the SF model is negligibly small.
Similarly, the SF* model yields almost identical cross sections to the original SF model and is therefore omitted from \Cref{fig:xsec_nucmod}.

\begin{figure}[htbp]
    \centering
    \includegraphics[width=0.49\linewidth]{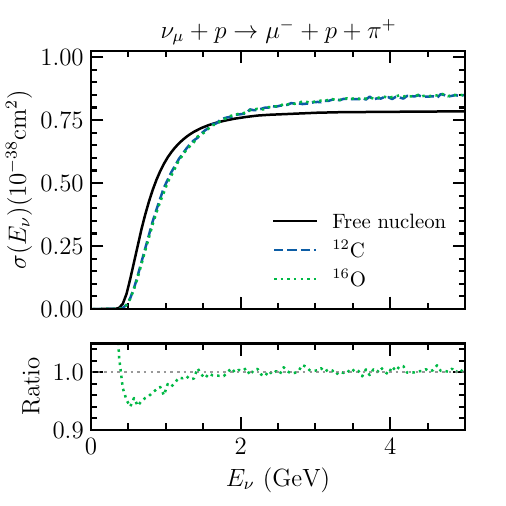}
    \hfill
    \includegraphics[width=0.49\linewidth]{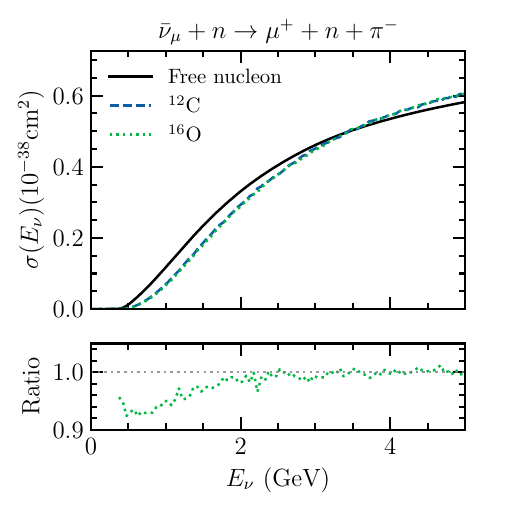}
    \caption{Single-pion production cross sections per nucleon on $^{12}\mathrm{C}$ and $^{16}\mathrm{O}$ as a function of $E_\nu$ given by the DCC model in NEUT; $\nu_\mu p \rightarrow \mu^- p \pi^+$ (left) and $\bar\nu_\mu n \rightarrow \mu^+ n \pi^-$ (right). These are calculated using the SF model with LFG-based Pauli blocking.
             The lower panels show the ratios of the oxygen cross section to the carbon cross section ($\sigma_{^{16}\mathrm{O}} / \sigma_{^{12}\mathrm{C}}$).}
    \label{fig:xsec_nucleus}
\end{figure}

The binding energy can introduce a nuclear dependence in the total cross section per nucleon due to the differences in the momentum and removal energy distributions.
\Cref{fig:xsec_nucleus} shows comparisons of the total cross section per nucleon calculated using the SF for carbon and oxygen.
Since oxygen has a deeper potential (higher removal energy) than carbon, it yields a slightly smaller cross section per nucleon.
The slight increase at the rising edge of the cross section is attributed to the lower single-nucleon knockout threshold of oxygen ($12.13$\,MeV) compared to carbon ($15.96$\,MeV)~\cite{C12:KELLEY201771,O16:AJZENBERGSELOVE19861}.
A similar comparison for RFG and LFG models exhibits no visible nuclear dependence, at least for light nuclei such as oxygen and carbon.

\begin{figure}[htbp]
    \centering
    \includegraphics[width=0.32\linewidth]{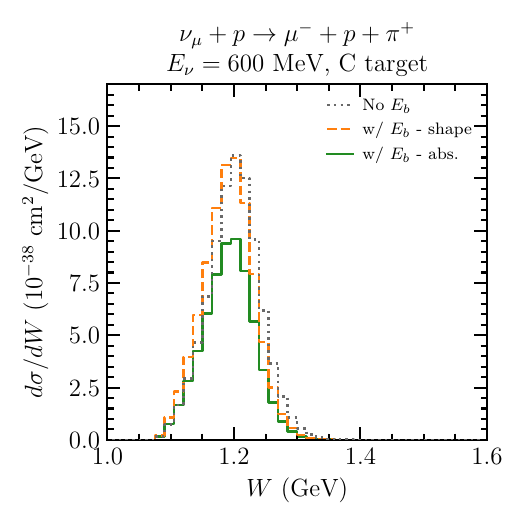}
    \hfill
    \includegraphics[width=0.32\linewidth]{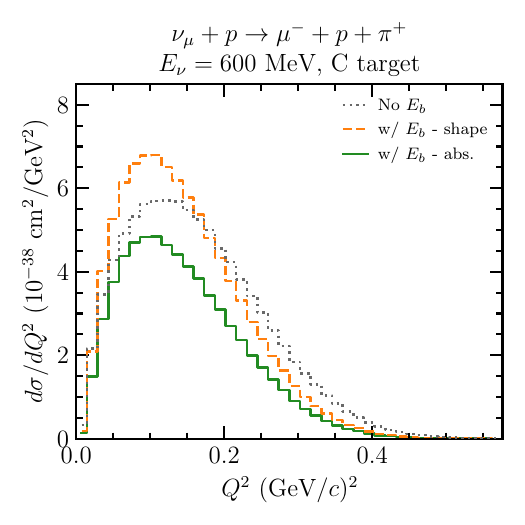}
    \hfill
    \includegraphics[width=0.32\linewidth]{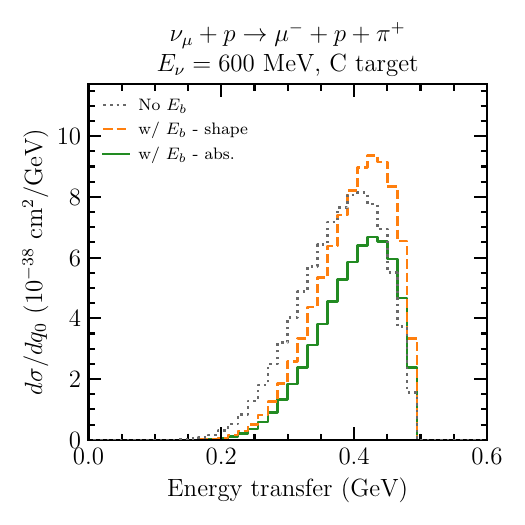}
    \\
    \includegraphics[width=0.32\linewidth]{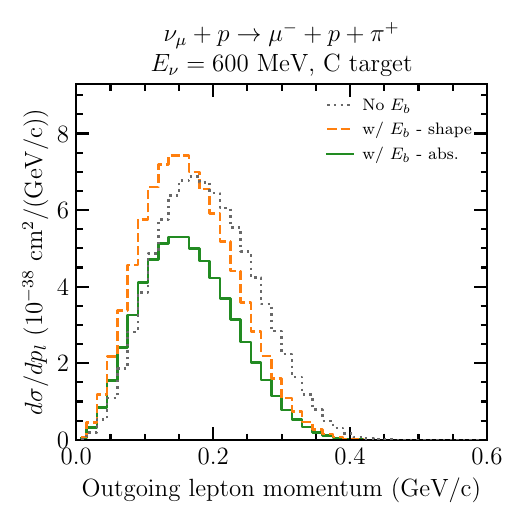}
    \hfill
    \includegraphics[width=0.32\linewidth]{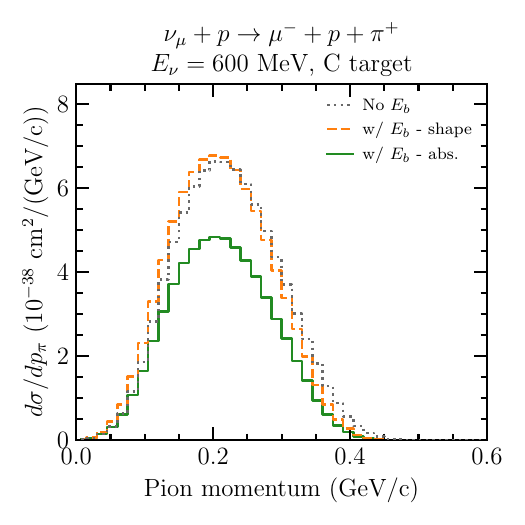}
    \hfill
    \includegraphics[width=0.32\linewidth]{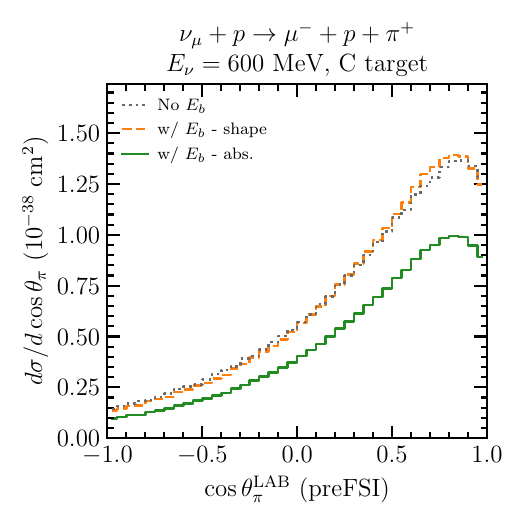}
    \caption{
    Differential cross sections for $\nu_\mu p \rightarrow \mu^- p \pi^+$ at a monochromatic neutrino energy of 600\,MeV on carbon given by the DCC model in NEUT.
    The LFG model is adopted for this result.
    The pre-FSI pion kinematics are shown.
    The gray and green histograms represent the results without and with binding energy $E_{\mathrm{b}}$, respectively.
    The orange histogram is the result with binding energy, but normalized to the area of the distribution without the binding energy for shape comparison.
    }
    \label{fig:LFG_Eb_numu}
\end{figure}

\begin{figure}[htbp]
    \centering
    \includegraphics[width=0.32\linewidth]{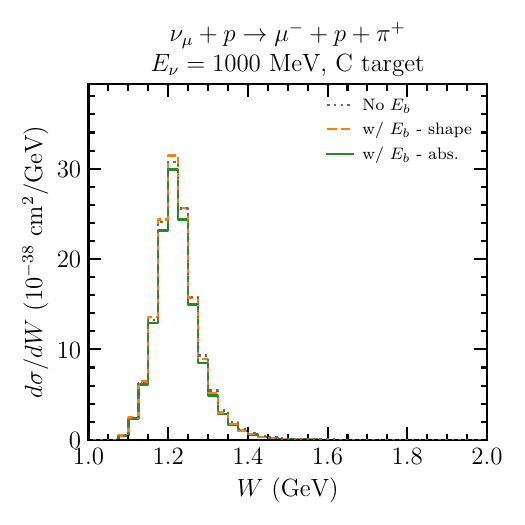}
    \hfill
    \includegraphics[width=0.32\linewidth]{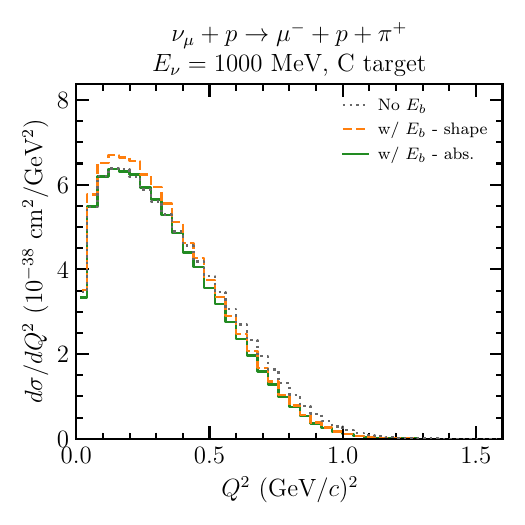}
    \hfill
    \includegraphics[width=0.32\linewidth]{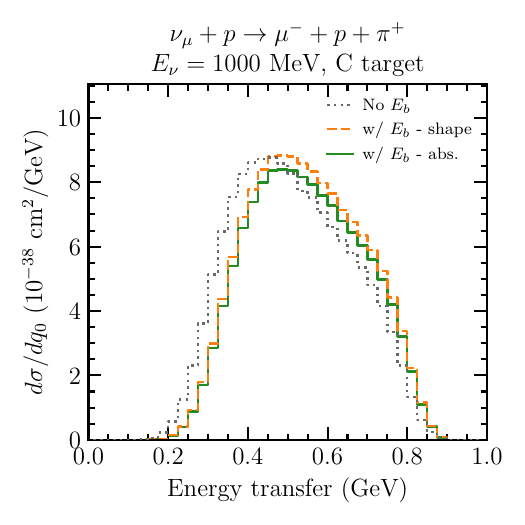}
    \\
    \includegraphics[width=0.32\linewidth]{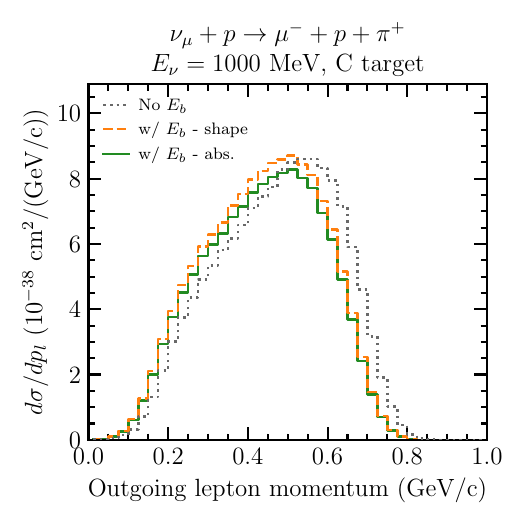}
    \hfill
    \includegraphics[width=0.32\linewidth]{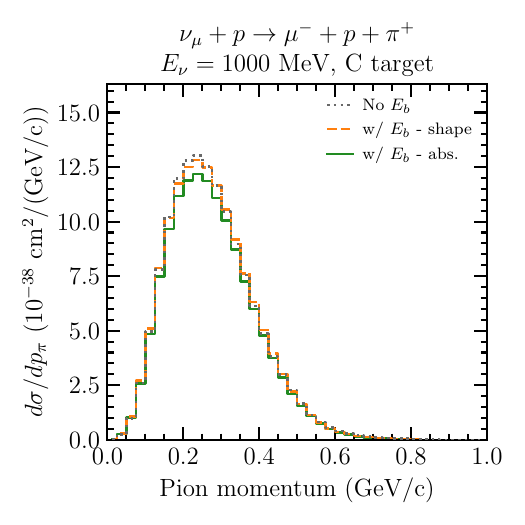}
    \hfill
    \includegraphics[width=0.32\linewidth]{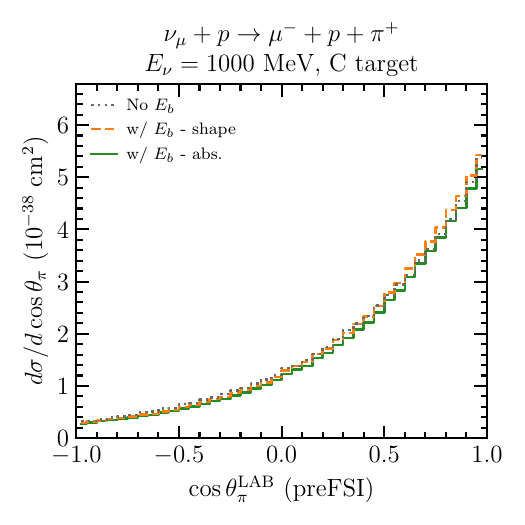}
    \caption{The same as \Cref{fig:LFG_Eb_numu}, but for $E_\nu=1000$\,MeV.}
    \label{fig:LFG_Eb_numu_1000}
\end{figure}

\Cref{fig:LFG_Eb_numu} shows the impact of the binding energy on the differential cross section at $E_\nu = 600\,$MeV.
The results for the LFG model are shown as an example, as other nuclear models yield similar changes.
Note that Pauli blocking is turned off in these results for consistency with \Cref{sec:5D_dcc}.
Introducing the binding energy requires a larger energy transfer ($q_0$).
As a result, the $Q^2$ distribution is significantly shifted toward smaller values, and the outgoing lepton momentum becomes substantially smaller.
It is also notable that the pion kinematics, such as momentum and scattering angle in the laboratory frame, remain unchanged in shape, showing only a change in normalization.
This behavior is expected because the same underlying differential cross section $d^2\sigma / (dW \, dQ^2)$ is assumed.
At a higher neutrino energy of $E_\nu=1000$\,MeV (\Cref{fig:LFG_Eb_numu_1000}), the impact of the binding energy becomes less pronounced.


\section{Summary and Prospects}
This paper presents three major updates to the implementation of the ANL-Osaka DCC model within the NEUT neutrino event generator.
First, adjusting the invariant-mass upper limit to $W=2.0\,\mathrm{GeV}$ establishes a consistent transition from SPP to DIS.
Second, the Adler frame effect is incorporated to fully account for the angular correlations of pion emission.
This update induces non-negligible modifications to pion kinematics with complicated dependencies on neutrino energy and differences between neutrinos and antineutrinos.
Finally, the binding energy is introduced to improve the modeling of nuclear effects.
This update significantly affects the predicted distributions, causing both overall cross-section suppression and a shift in outgoing lepton momentum.
Because these modifications show complicated dependencies on neutrino energy and flavor, performing full Monte Carlo event production is essential to quantitatively evaluate their impacts on ongoing analyses in experiments such as Super-Kamiokande and T2K.

Several future studies will build upon these updates.
While this work focuses on neutrino scattering, validation using electron scattering $(e,e')$ and semi-exclusive data is currently underway.
This is expected to provide a precise benchmark for testing the validity of the binding energy and refined nuclear effect models.
Comprehensive comparisons against various neutrino cross-section measurements will also be conducted.
In addition, benchmarking against other theoretical approaches, such as the HNV~\cite{HNV:PhysRevD.76.033005}, Ghent~\cite{Ghent:PhysRevD.103.053003}, and MK~\cite{MK:3rbk-gt2p} models, will be essential to quantify model-dependent uncertainties.
Furthermore, evaluating the impact on atmospheric neutrino background estimation for nucleon decay searches is of particular interest.
As demonstrated in Ref.~\cite{GiBUU_NDK:zgxd-zy7j}, nuclear-model choices strongly affect these background rates.
Thus, a systematic study of this model dependence using NEUT is critical for future analyses at the Super-Kamiokande and Hyper-Kamiokande experiments.
Finally, introducing the binding energy---particularly with high-resolution spectral functions---allows the excitation energy of the residual nucleus to be defined in principle, whereas it was previously ill-defined.
This capability provides a basis for modeling subsequent nuclear deexcitation processes, such as $\gamma$-ray and nucleon emissions, following SPP interactions.
These deexcitation processes will be investigated in NEUT using NucDeEx~\cite{NucDeEx:2v9j-ncf4,NucDeEx:PhysRevD.109.036009}, which is based on TALYS~\cite{TALYS:Koning2023}.
All these developments are expected to play a vital role in the upcoming precision era of neutrino physics led by Hyper-Kamiokande, DUNE, and JUNO.

\FloatBarrier
\acknowledgments
This work was partly supported by the JSPS Core-to-Core program through the International Research Center for Neutrino-Nucleus Interactions at the Institute for Cosmic Ray Research (ICRR), the University of Tokyo. 
S. Abe was supported by JSPS KAKENHI Grant No.~23KJ0319 and the RIKEN Special Postdoctoral Researchers (SPDR) Program.
The authors also thank Clarence Wret for discussions on the SPP models and the local Fermi gas implementation in NEUT.

\bibliographystyle{JHEP}
\bibliography{biblio.bib}

\end{document}